\documentclass{optica-article}

\journal{opticajournal} 

\articletype{Research Article}

\usepackage{float}
\usepackage{setspace}
\usepackage{lineno}

\usepackage{lineno}
\usepackage{textcomp}
\usepackage[utf8]{inputenc}
\usepackage{newunicodechar}
\newunicodechar{′}{\ensuremath{'}}

\begin{document}

\title{Machine-learning-enabled predictive polarization channel stabilization in fiber-optic quantum networks}

\author{Edward W. Steele, \authormark{1} Jacob E. Humberd, \authormark{2} Priya Drashni, \authormark{2} Mohmad Junaid Ul Haq, \authormark{1} Ike Deitch, \authormark{1} Donald R. Reising, \authormark{1,3,5} and Tian Li \authormark{2,4*}}

\address{\authormark{1}Research Institute, University of Tennessee at Chattanooga, Chattanooga, TN 37403, USA\\
\authormark{2}Department of Electrical \& Computer Engineering, FAMU–FSU College of Engineering, Florida State University, Tallahassee, FL 32310, USA\\
\authormark{3}Department of Electrical Engineering, University of Tennessee at Chattanooga, Chattanooga, TN 37403, USA\\
\authormark{4}FSU Quantum Initiative, Florida State University, Tallahassee, FL 32310, USA}



\email{\authormark{5}donald-reising@utc.edu}
\email{\authormark{*}tli6@fsu.edu} 


\begin{abstract*} 
Preserving the integrity of photonic quantum states transmitted through dynamically fluctuating optical fibers remains a fundamental challenge in realizing practical and scalable quantum networks. Conventional polarization stabilization schemes predominantly rely on reactive feedback, correcting channel-induced distortions only after they have been detected, often at the expense of additional optical hardware and auxiliary reference signals. Here, we demonstrate machine learning-driven predictive quantum channel stabilization that anticipates and proactively compensates for channel-induced polarization fluctuations. Using photon pairs generated via type-II spontaneous parametric down-conversion at 1570~nm, we characterize the temporal evolution of polarization amplitudes and relative phases at a sampling rate of 1~kHz across four distinct fiber-optic quantum channels, including two deployed metropolitan-scale fiber links. A two-layer long short-term memory (LSTM) network trained on diverse channel dynamics predicts polarization evolution over a 500~ms horizon, with average relative phase prediction errors as low as 0.12\% in mean squared error. By integrating the LSTM predictions with an electronically driven polarization controller, we experimentally demonstrate real-time predictive stabilization, achieving an average quantum state fidelity of approximately 0.99 across the four polarization states employed in the BB84 protocol. Accounting for the end-to-end system latency, high state fidelities are maintained over effective control windows ranging from 75 to 224~ms. These results establish the feasibility of shifting quantum channel stabilization from reactive feedback toward proactive, software-driven control, opening a new avenue for intelligent, adaptive, and readily scalable quantum networks.


\end{abstract*}

\section{Introduction}

Quantum cryptography provides a fundamentally different route to secure communication, in which security is guaranteed by the laws of quantum mechanics rather than by assumptions on computational complexity \cite{Gisin, Pirandola}. Its most prominent application, quantum key distribution (QKD), enables two remote parties to establish a shared secret key with information theoretic security \cite{Bennett, Shor}. Any attempt by an eavesdropper to intercept the transmitted quantum states inevitably disturbs them, allowing the intrusion to be detected. Unlike classical public key cryptography, QKD remains secure against adversaries equipped with quantum computers, providing long term security for transmitted data. These advantages have positioned QKD as a foundational component of future quantum networks and the quantum internet \cite{Goodenough,Langenfeld}.

QKD represents one of the most technologically mature applications of quantum information science, with increasingly widespread commercialization and deployment over existing optical communication infrastructure \cite{Dynes}. Many commercial discrete variable QKD systems employ the decoy state BB84 protocol \cite{Hwang, Lo} with weak coherent pulses, owing to its practical implementation and its robustness against photon number splitting (PNS) attacks \cite{Brassard}, and utilize either polarization or time bin/phase encoding depending on the transmission medium and system architecture. Polarization encoded QKD is particularly attractive owing to its relatively straightforward state preparation and measurement. However, its deployment over conventional single mode optical fibers necessitates robust polarization tracking and compensation to mitigate environmentally induced birefringence fluctuations and maintain low quantum bit error rates (QBERs). Improving the polarization stability of the quantum channel therefore directly benefits the practical deployment of QKD, which is the motivation of this work.

Despite these advantages, the practical performance of QKD over long distances is fundamentally limited by the quantum channel \cite{Gisin, Pirandola}. Since single photons cannot be amplified without destroying their quantum information, channel loss and noise directly reduce the achievable secure key rate. For polarization encoded protocols, an additional challenge arises from the fact that standard single mode fiber does not preserve the state of polarization. Temperature fluctuations and mechanical stress induce time varying birefringence along the fiber, continuously rotating the transmitted polarization state \cite{Gordon}. For narrowband photons, polarization mode dispersion (PMD) is small, and the dominant effect is a slow drift of the polarization state over time. In deployed fiber networks, fiber runs through buried conduits and aerial spans exposed to environmental variations and these effects are considerably stronger and less predictable than in laboratory conditions \cite{Ding}. Without active compensation, the resulting polarization drift increases the QBER and degrades the secure key rate \cite{Shi}. In this work, quantum channels consist of standard SMF-28 fiber, including 5~km and 10~km fiber spools in a tabletop configuration and two deployed round trip links on a metropolitan scale fiber network in downtown Chattanooga, Tennessee, spanning 4.5~km with 3.6~dB loss and 7~km with 6.4~dB loss, respectively.

Compensating for polarization drift first requires an accurate characterization of the quantum channel. Polarization encoded qubits are fully described by two parameters, the amplitude angle $\theta$, which determines the relative weight of the horizontal (H) and vertical (V) polarization components, and the relative phase $\phi$ between them. Monitoring the temporal evolution of $\theta$ and $\phi$ reveals the time scales and magnitude of the channel induced fluctuations, which in turn define the bandwidth and response time required of any stabilization system. The choice of integration time in this characterization establishes a trade off between photon counting statistics and temporal resolution, and therefore directly impacts the accuracy with which channel drift can be tracked.
The current widely adopted approach to channel control relies on hardware based feedback, in which classical reference signals are transmitted alongside the quantum signal, or key exchange is periodically interrupted to perform alignment routines, and the measured error is used to drive a polarization controller in a closed loop \cite{Xavier, Stevens, Chapman}. 

While these methods achieve effective compensation, they are subject to several practical constraints on the hardware side. When the reference signals are wavelength multiplexed with the quantum signal, the two wavelengths experience different polarization drift along the fiber, so that the correction derived from the reference does not exactly match the evolution of the quantum signal \cite{Xavier}. When they copropagate in the same fiber, spontaneous Raman scattering and crosstalk from the much stronger classical light leak noise photons into the quantum channel, even though the wavelengths are different \cite{Patel}. Alternatively, when the reference signals share the wavelength of the quantum signal and are time multiplexed, key distribution must be paused while the polarization is realigned to the intended measurement basis, which reduces the effective duty cycle and prevents continuous key distribution \cite{Xavier, Chen}. Hardware based compensation also adds considerable system overhead. Commercial QKD systems typically use separate transmitter and receiver units for the quantum channel and for the classical channels that carry synchronization and compensation signals, often over dedicated fibers\cite{Dynes, Patel}. Efforts to multiplex all of these signals onto a single fiber reduce the fiber count but make noise and crosstalk even more critical \cite{Patel}. As a result, hardware based schemes cannot achieve perfect compensation without either adding noise, correcting at a wavelength other than that of the quantum signal, or reducing the uptime of the quantum channel.

Beyond these hardware constraints, existing schemes share a more fundamental limitation on the technology side. Because they rely on feedback, they are inherently reactive and corrections are applied only after an error has been measured, so that the quantum state degrades between successive correction cycles. This limitation is set by the feedback principle itself and cannot be removed by improving the hardware alone.

Software based control offers an alternative approach to quantum channel stabilization~\cite{Palittapongarnpim2017,Ma2025,Du2026}. If the temporal evolution of the channel can be accurately predicted, corrections can be applied before the polarization error accumulates, rather than after it has been detected. From a resource perspective, such an approach shifts the burden of stabilization from additional optical hardware to computational processing, using only the measured channel parameters to anticipate future drift~\cite{Mavadia2017}. This reduces system complexity and allows the stabilization strategy to be updated or retrained as channel conditions change, without modification of the optical layout. Predictive control therefore addresses both limitations of current schemes. On the hardware side, it reduces the reliance on classical reference signals, additional wavelengths, and interrupted key exchange, and on the technology side, it replaces reactive feedback with proactive correction.

Recurrent neural networks are particularly well suited to this task, as they learn temporal dependencies directly from time series data~\cite{Flurin2020}. Among them, long short term memory (LSTM) networks capture both short and long range correlations while avoiding the vanishing gradient problem that limits conventional recurrent architectures \cite{Hochreiter, Steele}. These properties make LSTM networks a natural candidate for forecasting polarization drift in fiber channels, where the birefringence induced drift evolves slowly enough to be approximately deterministic over short timescales and is therefore predictable from its recent history.

In this work, we report machine learning driven predictive stabilization of a polarization encoded quantum channel using a two layer LSTM network. Photon pairs generated by a type-II spontaneous parametric down conversion (SPDC) biphoton source at 1570~nm are used to characterize $\theta (t)$ and $\phi (t)$ at a 1~kHz sampling rate across the four quantum channels. Trained on the combined dataset, the LSTM predicts the subsequent 500~ms of channel evolution from a 500~ms input window, and the predictions are transferred to an electronically driven polarization controller for real time correction. We further characterize the complete software and hardware process latency, which determines the usable stabilization window, and evaluate the stabilized quantum state through state fidelity measurements in the H, V, D, and A polarization bases. By shifting channel stabilization from reactive hardware feedback to proactive software prediction, this work addresses both the hardware overhead and the fundamental reactive limit of current polarization compensation schemes.

\section{Method}
\subsection{Experimental scheme}

\begin{figure}[htbp]
\centering\includegraphics[
width=1.0\textwidth]{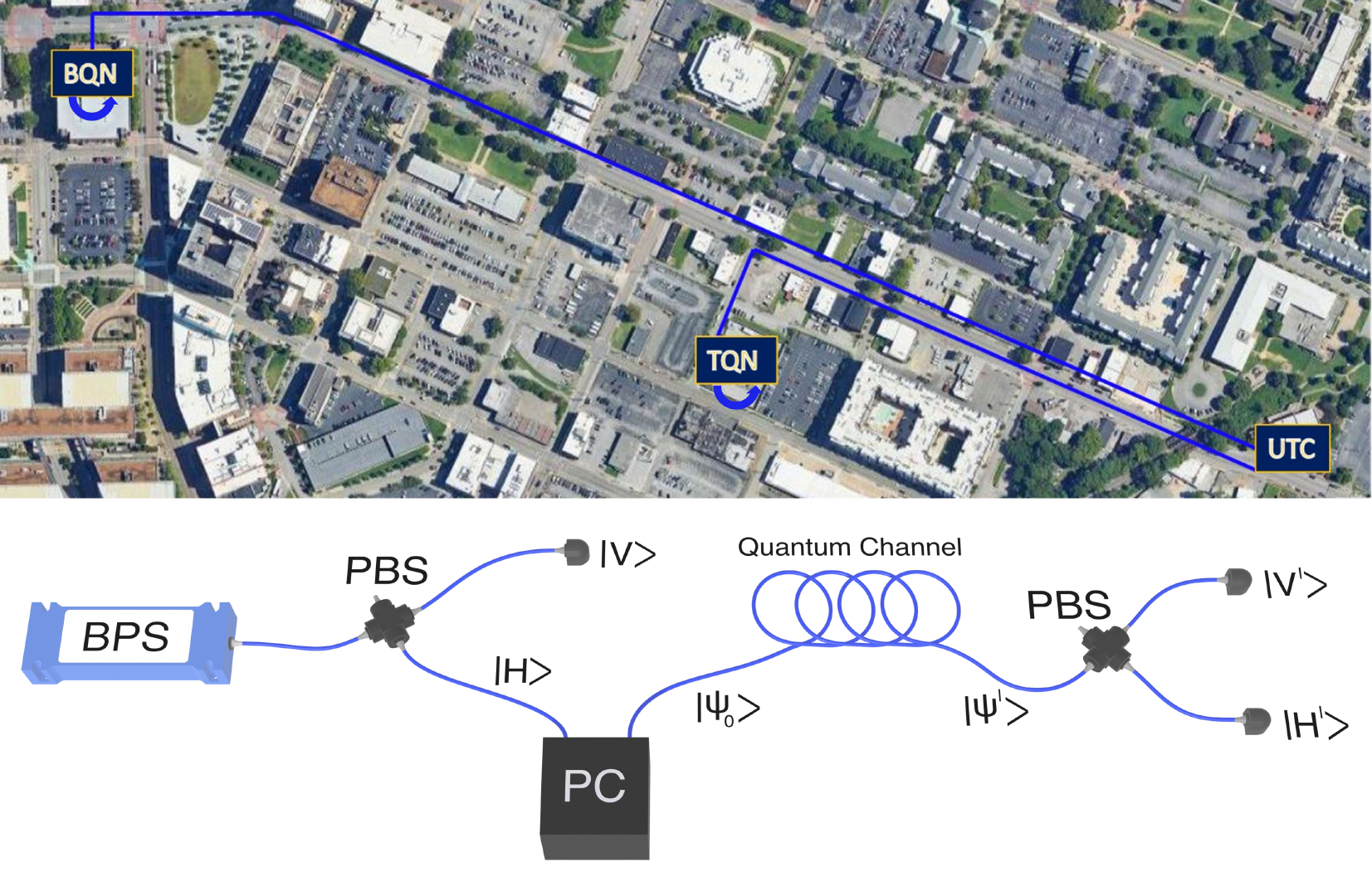}
\caption{Experimental configuration for characterizing channel-induced 
polarization transformations of polarization-encoded photonic qubits. 
Top: Map of the deployed metropolitan-scale fiber-optic quantum network 
in downtown Chattanooga, showing the University of Tennessee at 
Chattanooga (UTC) quantum node, the 10th Street Quantum Node (TQN), 
and the Broad Street Quantum Node (BQN). Bottom: Schematic of the 
experimental setup for quantum state preparation, transmission, and 
polarization-resolved detection. Orthogonally polarized photon pairs 
generated by a biphoton source (BPS) are separated by a polarizing 
beam splitter (PBS). The vertically polarized photons are retained 
locally as reference photons, while the horizontally polarized photons 
are directed through a polarization controller (PC) to prepare the 
desired input polarization state $\lvert\psi_0\rangle$. Following 
transmission through the fiber-optic quantum channel, the horizontal 
($H'$) and vertical ($V'$) polarization components of the output state 
$\lvert\psi'\rangle$ are separated by a second PBS and detected 
individually. Four distinct quantum channel configurations are investigated: (1) a 5-km SMF-28 fiber spool, (2) a 10-km SMF-28 fiber spool, (3) the UTC–TQN deployed fiber link, and (4) the UTC–BQN deployed fiber link.}
\label{fig:setup}
\end{figure}

The experimental configuration is illustrated in Fig.~\ref{fig:setup}. The quantum light source is a biphoton source (BPS) based on type-II, frequency-degenerate SPDC in a periodically poled potassium titanyl phosphate (PPKTP) crystal.
A pump laser operating at a wavelength of $\lambda_{\mathrm{pump}}=785~\mathrm{nm}$ drives the nonlinear optical process, in which a pump photon is spontaneously converted into a pair of lower-energy photons with orthogonal polarizations. Under frequency-degenerate operation, the signal and idler photons are generated with identical central wavelengths of $\lambda_{\mathrm{signal}}=\lambda_{\mathrm{idler}}=1570~\mathrm{nm}$ and a spectral bandwidth of 3~nm, while satisfying energy conservation throughout the spontaneous parametric down-conversion process. The type-II phase-matching configuration produces orthogonally polarized signal and idler photons, conventionally designated as horizontal (H) and vertical (V), respectively. Due to the birefringence of the PPKTP crystal, the two photons experience intrinsically different group velocities, resulting in a relative temporal delay upon exiting the crystal. This temporal walk-off can be compensated using appropriate optical elements when temporal indistinguishability is required. The generated photon pairs are separated into H and V polarized photons using a polarizing beam splitter (PBS). The V-polarized photons are retained locally as a reference, while the H-polarized photons are directed through a polarization controller (PC), which transforms their initial polarization into an arbitrary input polarization state, $|\psi_0\rangle=\mathrm{cos}(\theta_0/2) |H\rangle + e^{i\phi_0} \mathrm{sin}(\theta_0/2)|V\rangle$. The PC is electronically controlled through a digital-to-analog converter (DAC), which converts digital control parameters into analog signals that are subsequently applied to a voltage controller. The voltage controller drives the polarization modulating elements, inducing changes in the optical birefringence and thereby adjusting the output state of polarization. Each stage of this control process introduces a finite latency, which must be characterized and minimized to enable real-time quantum channel stabilization. Following the PC, a PBS separates the horizontal (H′) and vertical (V′) polarization components of the output state, $|\psi'\rangle = \mathrm{cos}(\theta'/2) |H\rangle + e^{i\phi'} \mathrm{sin}(\theta'/2) |V\rangle$, and directs them to separate channels of a superconducting nanowire single-photon detector (SNSPD). The electrical pulses generated by each detection event are routed to the corresponding input channels of a multichannel time tagger, which records the channel identifier and arrival time of each detected photon with a temporal resolution of 5~ps. The resulting time-tagged detection events are stored for subsequent data processing and analysis. 

In general, $\theta'=\theta_0+\theta(t)$ and $\phi'=\phi_0+\phi(t)$, where $\theta(t)$ and $\phi(t)$ represent the channel induced variations in the respective polarization parameters. Here, the quantum channels are assumed to be effectively non-depolarizing, with polarization dependent loss and phase retardation remaining approximately constant over the relevant acquisition timescales. Polarization mode dispersion (PMD) is further assumed to introduce only minor polarization decoherence across the photon bandwidth, allowing each channel to be approximated by a frequency independent Jones matrix. Specifically, for photons with a spectral bandwidth of 2~nm centered at 1570~nm propagating through 10~km of SMF-28 fiber, a representative PMD coefficient of \(0.1\,\mathrm{ps}/\sqrt{\mathrm{km}}\) yields a characteristic differential group delay (DGD) of \(\Delta\tau\approx0.32\,\mathrm{ps}\) between the two principal states of polarization (PSP) of the quantum channel, corresponding to \(\Delta\omega\Delta\tau\approx0.5\), where \(\Delta\omega\) denotes the photon angular frequency bandwidth. Although this value does not strictly satisfy \(\Delta\omega\Delta\tau\ll1\), it corresponds to only approximately 2\% polarization coherence loss under the first order PMD approximation, assuming a Gaussian spectral intensity distribution with a 2~nm full width at half maximum (FWHM). Thus, approximating the quantum channel by a single, effectively frequency-independent Jones matrix remains reasonable within the estimated coherence loss tolerance~\cite{Gordon}.

The two parameters defining a polarization encoded qubit are examined under four distinct quantum channel configurations: (1) a 5-km SMF-28 fiber spool, (2) a 10-km SMF-28 fiber spool, (3) the deployed fiber link between the University of Tennessee at Chattanooga (UTC) and the 10th Street Quantum Node (TQN), and (4) the deployed fiber link between UTC and the Broad Street Quantum Node (BQN). The fiber spools are characterized using a tabletop experimental setup, while the deployed network links are characterized using round-trip fiber configurations connecting the local quantum node at UTC to TQN and BQN, respectively. The UTC–TQN round-trip link spans 4.5~km with an optical loss of 3.6~dB, whereas the UTC–BQN round-trip link spans 7~km with an optical loss of 6.4~dB. 

\begin{figure}[htbp]
\centering\includegraphics[trim={0cm 3.5cm 0cm 3.5cm}, clip,width=1.0\textwidth]{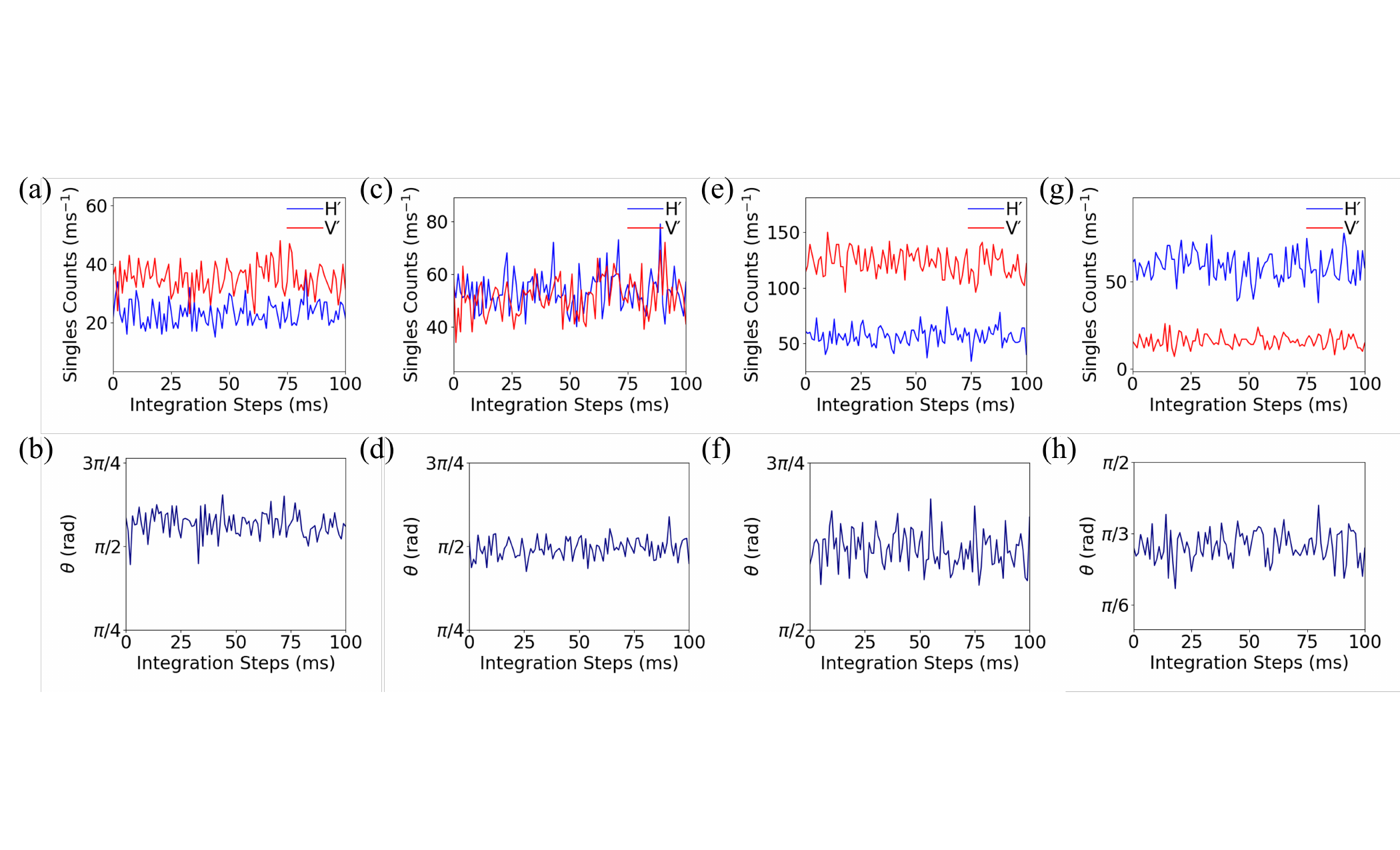}
\caption{Time-resolved polarization characterization of photonic qubits 
transmitted through four fiber-optic quantum channels. The upper panels 
(a), (c), (e), and (g) show the photon counts recorded in the horizontal 
($H'$, blue) and vertical ($V'$, red) polarization detection channels 
over successive 1~ms integration intervals. The corresponding lower 
panels (b), (d), (f), and (h) show the temporal evolution of the 
polarization amplitude parameter $\theta(t)$, reconstructed from the 
normalized photon count fractions using Eq.~(3). The four channel 
configurations are (a, b) a 5-km SMF-28 fiber spool, (c, d) a 10-km 
SMF-28 fiber spool, (e, f) the deployed UTC--TQN round-trip fiber link, 
and (g, h) the deployed UTC--BQN round-trip fiber link.}
\label{fig:theta}
\end{figure}

A temporal integration window is needed to obtain $\theta(t)$ and $\phi(t)$. The integration time determines the number of photon detection events accumulated within each acquisition interval, establishing a trade-off between photon counting statistics and the temporal resolution of polarization drift characterization. Shorter integration windows enable faster tracking of polarization fluctuations but reduce the number of detected photons available for reliable statistical estimation. In this study, an integration time of 1~ms is selected, corresponding to a sampling rate of 1~kHz for monitoring the time dependent polarization drift. The recorded photon arrival timestamps are partitioned into consecutive 1~ms integration intervals, and the detection events within each interval are sorted according to their corresponding H- and V-polarization detection channels. The resulting time-resolved photon counts for the different quantum channels are presented in Figs.~\ref{fig:theta}(a), (c), (e), and (g). The normalized photon count fractions associated with the H and V polarization components are calculated as
\begin{equation}
    \label{eq:c1}
    c_1(t) = \frac{H(t)}{H(t)+V(t)},
\end{equation}

\begin{equation}
    \label{eq:c2}
    c_2(t) = \frac{V(t)}{H(t)+V(t)},
\end{equation}
where $H(t)$ and $V(t)$ represent the photon counts recorded in the respective polarization channels within each integration interval. The normalized quantities $c_1(t)$ and $c_2(t)$ correspond to the detection probabilities of the horizontal and vertical polarization components, respectively, and are related to their squared probability amplitudes. The polarization amplitude parameter $\theta(t)$ is subsequently determined from
\begin{equation}
    \label{eq:thc}
    \theta(t) = 2\cos^{-1}\left(\sqrt{c_1(t)}\right)
    = 2\sin^{-1}\left(\sqrt{c_2(t)}\right).
\end{equation}
The temporal evolution of $\theta(t)$ is then acquired from successive 1~ms integration intervals, with the results for the different quantum channels presented in Figs.~\ref{fig:theta}(b), (d), (f), and (h).

To characterize the temporal evolution of the relative polarization phase, $\phi(t)$, photon coincidence events between the V-polarized reference photons and the H′- and V′-polarized output photons are analyzed separately over successive 1~ms integration intervals.
For each integration interval, coincidence histograms are constructed from the relative photon arrival times, enabling the extraction of the temporal displacement, $\Delta\tau$, between the V–H′ and V–V′ coincidence peaks. Variations in this displacement arise from fiber birefringence induced polarization drift, which, although potentially arbitrary in its evolution, is assumed to occur sufficiently slowly to be approximated as deterministic over the 1~ms acquisition timescale. To express the measured temporal displacement as an equivalent phase shift, a time-to-phase conversion is performed using the measured characteristic temporal separation between the signal and idler photons of a biphoton pair as the normalization reference. The corresponding phase shift is then given by
\begin{equation}
    \label{eq:phc}
 \phi_{\mathrm{}}(t)=2\pi\frac{\Delta \tau(t)}{T_{s}},
\end{equation}
where $\phi(t)$ represents the phase shift in radians, $\Delta\tau(t)$ denotes the measured temporal displacement within each 1~ms integration interval, and $T_{s}$ denotes the measured mean relative temporal delay between the signal and idler photons of each photon pair generated by the SPDC source. 


\begin{figure}[htbp]
\centering\includegraphics[trim={0cm 3.5cm 0cm 3.5cm}, clip,width=1.0\textwidth]{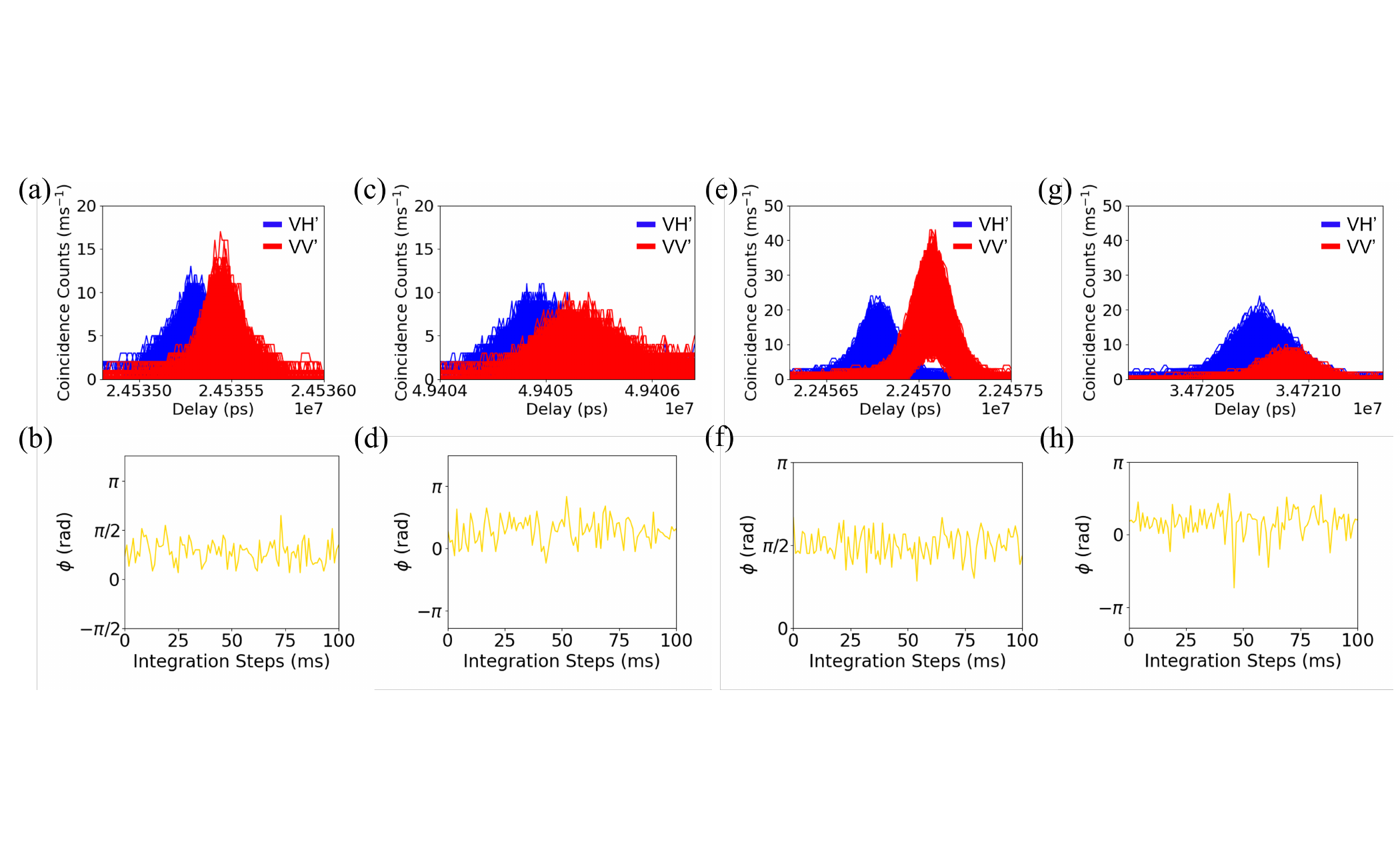}
\caption{ Coincidence-based characterization of the temporal evolution 
of the inferred relative polarization phase $\phi(t)$ for four 
fiber-optic quantum channels. Panels (a), (c), (e), and (g) show the 
accumulated coincidence histograms between the vertically polarized 
reference photons and the horizontal ($H'$) and vertical ($V'$) 
polarization components of the transmitted photons. Panels (b), (d), 
(f), and (h) show the corresponding temporal evolution of $\phi(t)$, 
inferred from the temporal displacement between the two coincidence 
peaks over successive 1~ms integration intervals using Eq.~(4). 
The four channel configurations are (a, b) a 5-km SMF-28 fiber spool, 
(c, d) a 10-km SMF-28 fiber spool, (e, f) the deployed UTC--TQN 
round-trip fiber link, and (g, h) the deployed UTC--BQN round-trip 
fiber link.}
\label{fig:phi}
\end{figure}

The accumulated coincidence histograms for the four quantum channel configurations are presented in Figs.~\ref{fig:phi}(a), (c), (e), and (g). A coincidence window of 1.2~ns is employed for the 5~km fiber spool, TQN, and BQN configurations, whereas a wider window of 2.4~ns is required for the 10~km fiber spool to accommodate the increased temporal broadening associated with chromatic dispersion. Given a typical chromatic dispersion coefficient of $D\approx17~\mathrm{ps/(nm\cdot km)}$ for SMF-28 fiber at 1570~nm, the 10~km fiber spool exhibits the largest accumulated chromatic dispersion among the four quantum channel configurations. The corresponding  temporal evolution of the relative phase, $\phi(t)$, obtained using successive 1~ms integration windows, are presented in Figs.~\ref{fig:phi}(b), (d), (f), and (h). It is important to note that the inferred fluctuations in $\theta(t)$  and $\phi(t)$ may also include contributions from the bi-photon source and detection 
electronics, in addition to those originating from the quantum channels themselves. To isolate the polarization fluctuations truly associated with the quantum channels, the higher frequency fluctuations attributable to the photon source and detection electronics are suppressed using a low-pass Butterworth filter, as detailed in the following section. With the temporal evolution of both polarization parameters, $\theta(t)$ and $\phi(t)$, characterized, the resulting time series data provide the basis for subsequent neural network training and predictive quantum channel stabilization.

\subsection{Long short-term memory architecture}

An LSTM network is a specialized recurrent neural network architecture in which information is selectively retained, updated, and propagated through a memory cell regulated by three gating mechanisms: the input, forget, and output gates. This gated architecture enables the network to learn temporal dependencies across different timescales while mitigating the vanishing gradient problem associated with conventional recurrent neural networks \cite{Hochreiter, Steele}. In this work, an LSTM neural network is trained on historical time traces of the measured amplitudes and relative phases to predict their future temporal evolution. These predictions are subsequently used to proactively compensate for polarization fluctuations in the quantum channels, enabling high-fidelity quantum state transmission over short prediction horizons on the order of several hundred milliseconds. This section describes the data preparation procedure, the LSTM network architecture, and the model training and prediction methodology.

To isolate the polarization fluctuations associated with the quantum channels, higher frequency fluctuations attributable to the photon source and detection electronics are suppressed using a low-pass Butterworth filter, which provides a maximally flat magnitude response in the passband and a monotonic roll-off without ripple in either the passband or stopband. The magnitude response of the filter is given by
\begin{equation}
    \label{eq:bwlpf}
    |H(j\omega)| =
    \frac{1}{\sqrt{1+\left(\frac{\omega}{\omega_c}\right)^{2n}}},
\end{equation}
where $\omega$ is the angular frequency, $\omega_c$ is the 
$-3$~dB cutoff angular frequency, and $n$ is the filter order. 
In this work, a fifth-order ($n=5$) Butterworth filter is employed, with its cutoff frequency selected such that fluctuations originating  from the photon source and detection electronics, characterized in  the absence of the quantum channel, are reduced to near-DC levels, thereby preserving the relevant low frequency polarization dynamics 
induced mainly by the quantum channels.

\begin{figure}[htbp]
\centering\includegraphics[trim={0cm 2cm 0cm 2cm}, clip,width=1.0\linewidth]{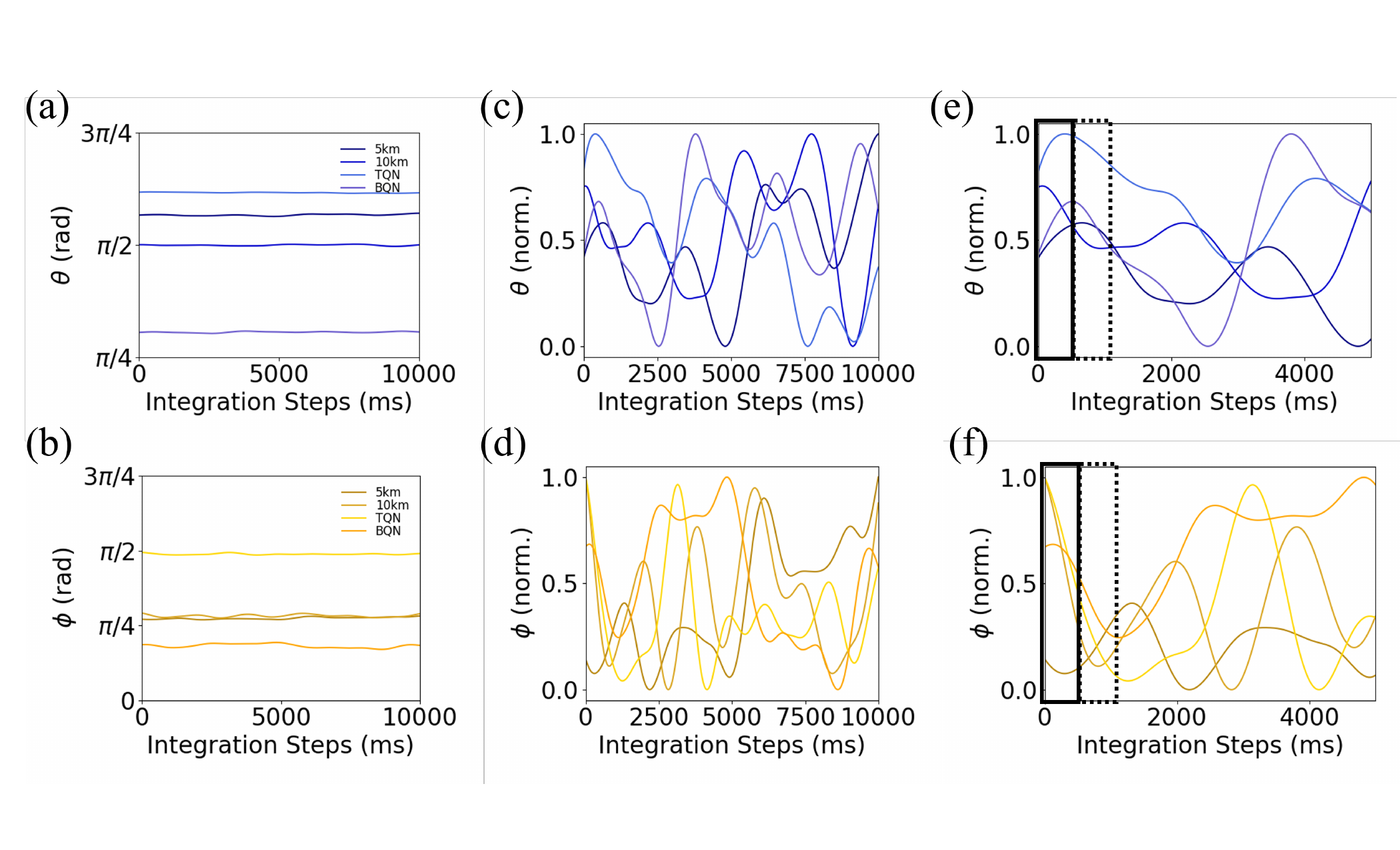}
\caption{Data preparation for LSTM training. (a)--(b) Time traces after low-pass Butterworth filtering. (c)--(d) Time traces after min--max normalization. (e)--(f) Construction of input--target sequence pairs using the sliding-window approach.}
\label{fig:lstmtraining}
\end{figure}

Four datasets, each spanning 50~s, were acquired for the four quantum channels: (1) the 5~km in-house fiber spool, (2) the 10~km in-house fiber spool, (3) the UTC--TQN round-trip link, and (4) the UTC--BQN round-trip link. To prepare the data for LSTM training, each dataset is independently normalized to the range $[0,1]$ using min--max normalization, according to
\begin{equation}
    X_{\mathrm{std}}=\frac{X-X_{\mathrm{min}}}{X_{\mathrm{max}}-X_{\mathrm{min}}}
    \label{eq:norm1}
\end{equation}
\begin{equation}
    X_{\mathrm{norm}}=X_{\mathrm{std}}\cdot(X_{\mathrm{max}}-X_{\mathrm{min}}) + X_{\mathrm{min}}
    \label{eq:norm2}
\end{equation}

A sliding-window approach is then applied to the normalized amplitudes and relative phases to construct input--target sequence pairs for LSTM training. Each pair consists of two consecutive 500~ms time windows, with the first serving as the input sequence and the second as the target output sequence. The LSTM is thus trained to predict the temporal evolution of the amplitudes and relative phases over a 500~ms prediction horizon based on their preceding 500~ms time traces. The complete data preparation workflow for LSTM training is illustrated in Fig.~\ref{fig:lstmtraining}.

\begin{figure}[htbp]
\centering\includegraphics[trim={0cm 0.5cm 0cm 0.5cm}, clip,width=0.8\linewidth]{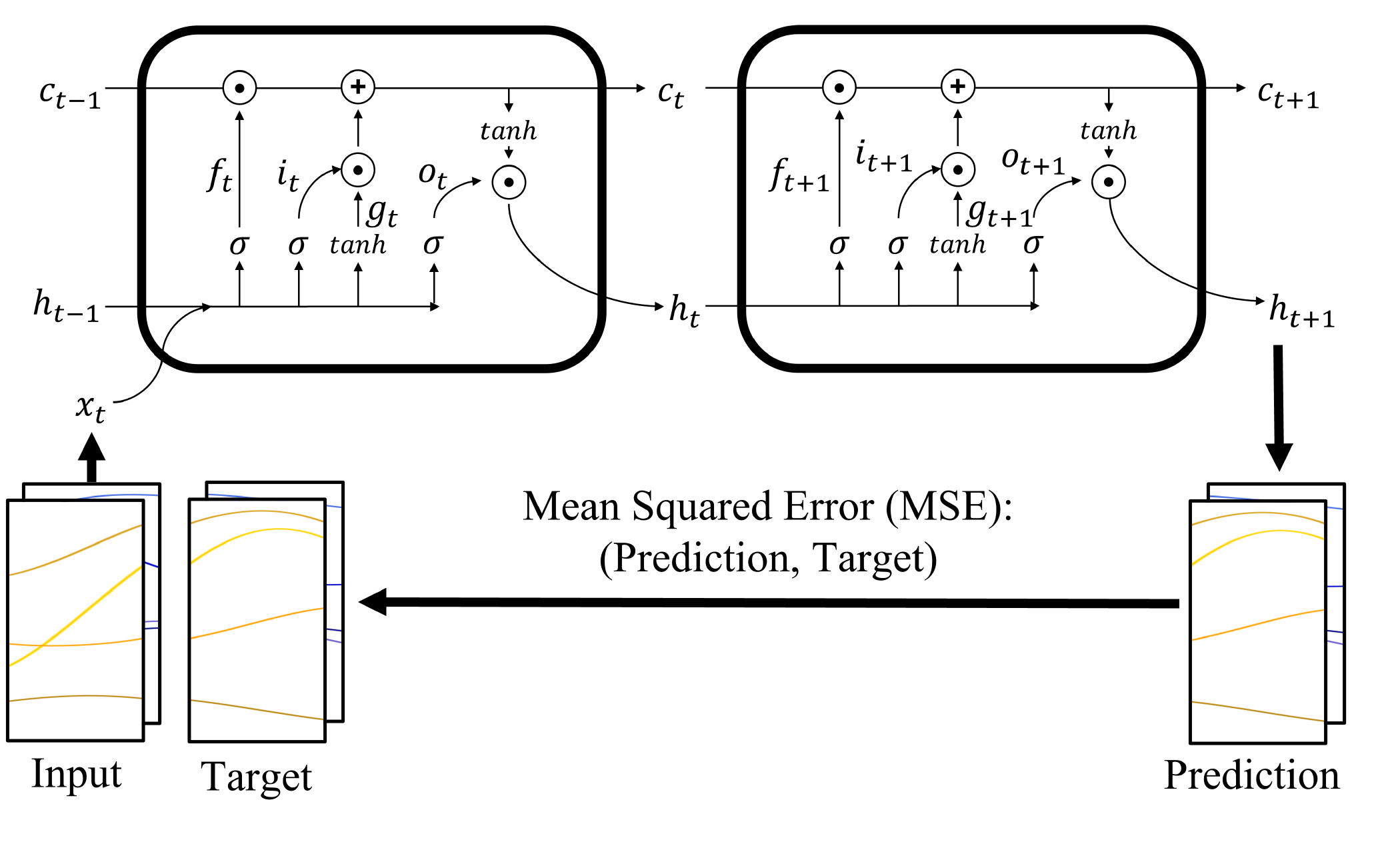}
\caption{Computational flow diagrams of the two-layer LSTM architecture for predicting amplitude and relative phase.}
\label{fig:lstmflow}
\end{figure}


The LSTM architecture consists of two LSTM layers followed by a fully connected linear layer. The input to the first LSTM layer 
is a 500~ms time window extracted from the corresponding dataset, with its initial hidden and cell states initialized to zero. Conventionally, for a univariate time series, the input feature dimension is one, while the sequence length corresponds to the number of temporal samples within each window. In this work, however, a dimension-permutation strategy is employed to interchange the input feature dimension and the sequence length. This strategy plays an important role in both the architectural design and the prediction performance of the LSTM model. The first LSTM layer maps the input features onto a hidden-state 
representation, with the resulting hidden and cell states passed 
to the second LSTM layer. The final hidden state of the second 
LSTM layer is subsequently fed into a fully connected linear layer, which maps the hidden-state representation onto an output sequence spanning 500~ms, thereby matching the temporal extent of the original input window. The dimension-permutation strategy facilitates the learning of fine-scale temporal features within each sliding window, enabling the model to capture the underlying dynamics of the polarization fluctuations. The computational workflows, including the input sequence, the 
two-layer LSTM architecture, the predicted output sequence, and 
the evaluation of the mean squared error (MSE) between the predicted and target sequences, are illustrated in 
Fig.~\ref{fig:lstmflow} for the 
amplitude and relative phase.

\section{Results}

In this section, we present the results of LSTM-based prediction, numerical simulations of polarization stabilization, and experimental demonstrations of real-time quantum channel control. Since the prediction and stabilization of the polarization amplitude parameter \(\theta(t)\) follow the same methodology as those of the relative phase \(\phi(t)\), we focus primarily on the latter for clarity and brevity, omitting the corresponding details for \(\theta(t)\).

\subsection{Relative phase evolution prediction}

\begin{figure}[htbp]
\centering\includegraphics[trim={0cm 1cm 0cm 1cm}, clip,width=1.0\textwidth]{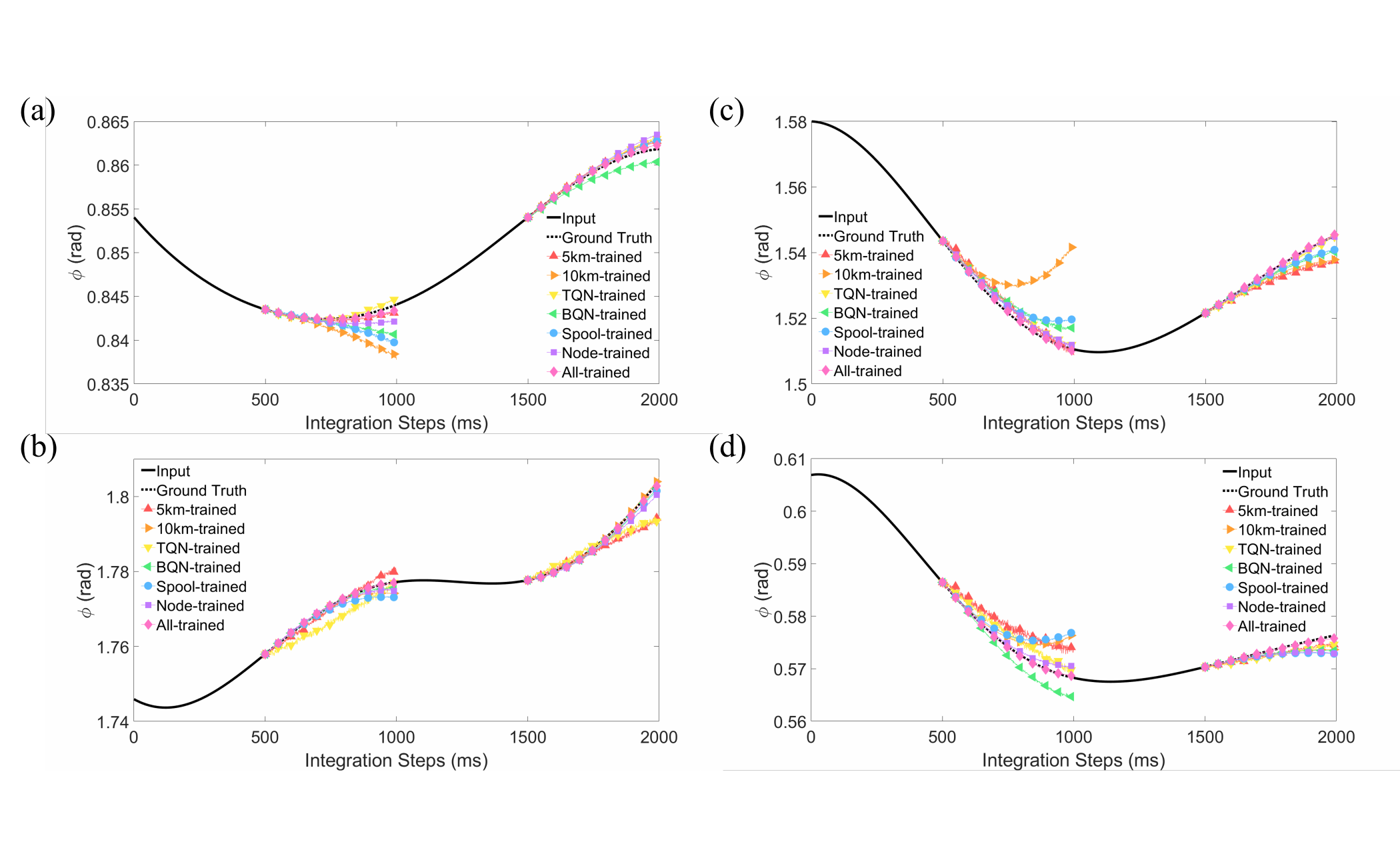}
\caption{ Relative phase prediction using trained LSTM models for four fiber-optic channels: (a) a 5-km fiber spool, (b) a 10-km fiber spool, (c) the deployed fiber link to TQN, and (d) the deployed fiber link to BQN. The solid and dotted black curves represent the measured relative phase within the input and prediction windows, respectively. The colorful curves with different markers represent the predictions obtained from LSTM models trained on the 5-km fiber spool dataset, the 10-km fiber spool dataset, the TQN dataset, the BQN dataset, the combined fiber spool dataset, the combined deployed fiber link dataset, and the combined four channel dataset.}
\label{fig:LSTMpretain}
\end{figure}

The predictive performance of the trained LSTM models is evaluated using relative phase measurements \(\phi(t)\) acquired from the aforementioned four distinct fiber-optic channels: (1) a 5-km in-house fiber spool, (2) a 10-km in-house fiber spool, (3) a deployed fiber link to TQN, and (4) a deployed fiber link to BQN. Seven LSTM models are considered, trained separately on (1) the 5-km fiber spool dataset, (2) the 10-km fiber spool dataset, (3) the TQN dataset, (4) the BQN dataset, (5) both fiber spool datasets, (6) both deployed fiber link datasets, and (7) a combined dataset comprising data from all four channels. For each channel, two prediction windows are selected within a representative 2~s measurement interval to evaluate the ability of the trained models to predict the temporal evolution of the relative phase. In each case, a 500~ms sequence of measured relative phase values is provided as input to the LSTM model, which subsequently predicts the relative phase evolution over the following 500~ms. Specifically, the measured relative phase from 0 to 499~ms is used to predict its evolution from 500 to 999~ms. This procedure is repeated using measurements from 1000 to 1499~ms to predict the relative phase from 1500 to 1999~ms. The predicted phase evolutions are then compared with the corresponding experimentally measured values (ground truth), as shown in Fig.~\ref{fig:LSTMpretain}.

\begin{table}[htbp]
\singlespacing
\centering
\caption{Mean squared errors (MSEs) of relative phase predictions obtained using the seven trained LSTM models across four fiber-optic channels. MSE-1 and MSE-2 correspond to the first and second 500~ms prediction windows shown in Fig.~\ref{fig:LSTMpretain}, respectively.\label{tab:prelstmmse}}
\resizebox{1.0\textwidth}{!}{%
\begin{tabular}{l cc cc cc cc}
\hline
& \multicolumn{2}{c}{5~km} & \multicolumn{2}{c}{10~km} & \multicolumn{2}{c}{TQN} & \multicolumn{2}{c}{BQN} \\
\cline{2-3} \cline{4-5} \cline{6-7} \cline{8-9}
Trained Model & MSE-1 & MSE-2 & MSE-1 & MSE-2 & MSE-1 & MSE-2 & MSE-1 & MSE-2\\
\hline
5~km-trained & 1.21\% & 1.71\% & 1.96\% & 16.35\% & 4.31\% & 16.73\% & 15.04\% & 0.87\%\\
10~km-trained & 63.28\% & 2.19\% & 1.32\% & 0.11\% & 210.81\% & 11.64\% & 12.04\% & 1.49\%\\
TQN-trained & 0.95\% & 2.88\% & 11.33\% & 13.14\% & 3.31\% & 0.94\% & 4.08\% & 1.35\%\\
BQN-trained & 18.09\% & 9.27\% & 0.31\% & 0.63\% & 13.99\% & 5.25\% & 5.34\% & 1.62\%\\
Spool-trained & 29.37\% & 1.66\% & 3.17\% & 0.59\% & 16.65\% & 3.67\% & 15.53\% & 2.49\%\\
Node-trained & 6.48\% & 5.06\% & 0.64\% & 2.09\% & 2.67\% & 0.05\% & 0.79\% & 2.21\%\\
All-trained & \textbf{0.58\%} & \textbf{0.38\%} & \textbf{0.03\%} & \textbf{0.17\%} & \textbf{0.09\%} & \textbf{0.09\%} & \textbf{0.04\%} & \textbf{0.05\%}\\
\hline
\end{tabular}}
\end{table}

Table~\ref{tab:prelstmmse} summarizes the predictive performance of the seven trained LSTM models in terms of the mean squared error (MSE) between the predicted and experimentally measured (ground truth) relative phase evolutions. The models trained exclusively on individual fiber spool datasets exhibit considerable variations in predictive accuracy across different channels and prediction windows, suggesting limited generalizability to phase fluctuations under different environmental conditions. In contrast, the model trained on the combined dataset comprising all four fiber-optic channels consistently achieves low prediction errors, with reported MSE values ranging from 0.03\% to 0.58\%. These results suggest that incorporating phase fluctuation data from diverse fiber-optic channels into the training process improves the robustness of the LSTM model against variations in temporal phase dynamics. Accordingly, the model trained on all four datasets is selected for subsequent phase stabilization simulations and real-time quantum channel control using an active polarization controller.

\subsection{Simulated relative phase stabilization}


To evaluate the effectiveness of LSTM-based predictive compensation for mitigating channel-induced relative phase fluctuations, numerical simulations are performed using experimentally measured phase evolutions from the four fiber-optic channels. Based on the comparative analysis presented in Sec. 3.1, the LSTM model trained on the combined dataset comprising all four channels is employed for the simulated stabilization.

\begin{figure}[ht]
\centering\includegraphics[trim={0cm 1cm 0cm 1cm}, clip,width=1.0\textwidth]{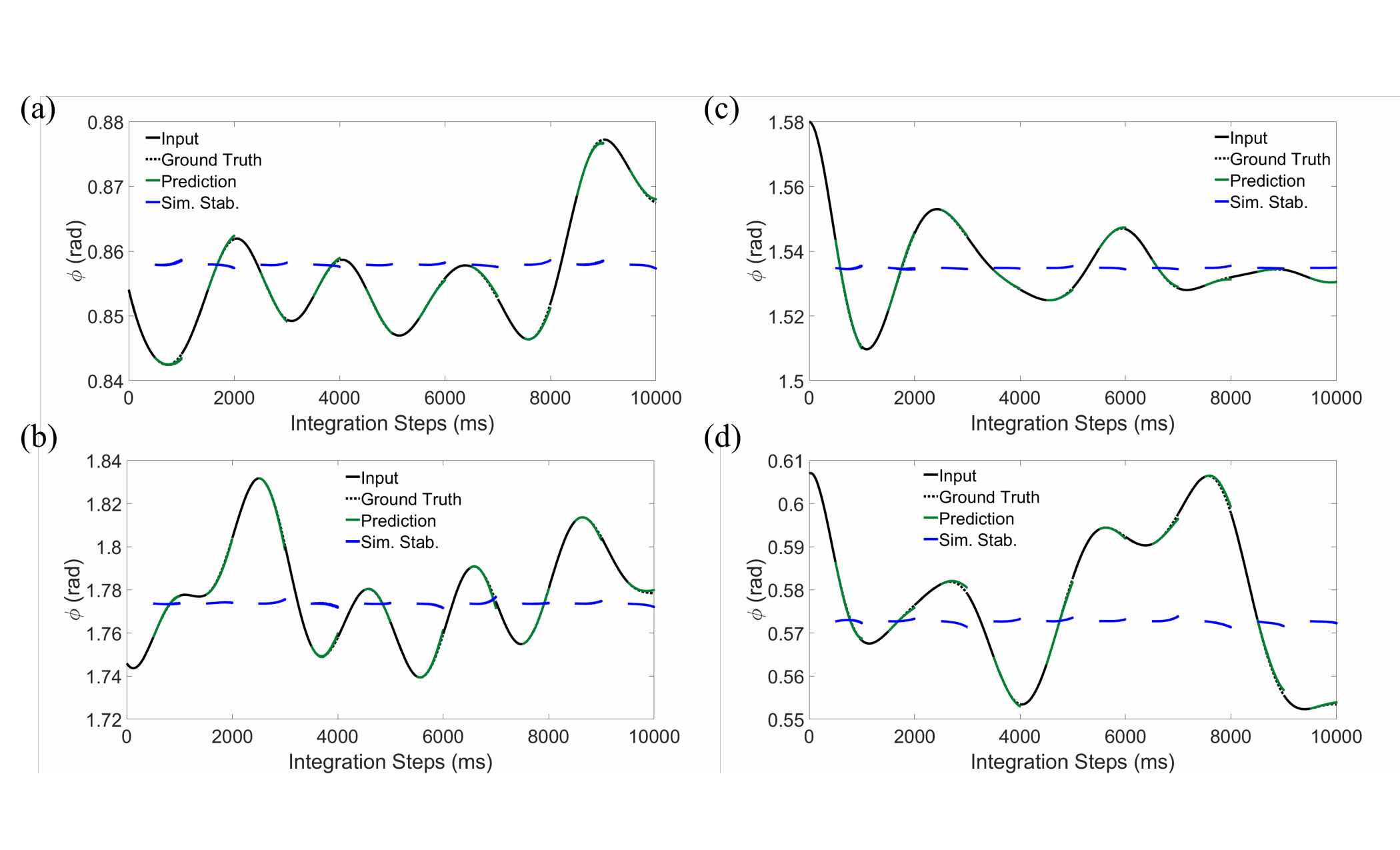}
\caption{Simulated relative phase stabilization based on LSTM-enabled predictive compensation for four fiber-optic channels: (a) a 5-km fiber spool, (b) a 10-km fiber spool, (c) the deployed fiber link to TQN, and (d) the deployed fiber link to BQN. The solid and dotted black curves represent the experimentally measured relative phase within the input and prediction windows, respectively. The green curves represent the LSTM-predicted relative phase evolutions, and the blue curves represent the relative phase after numerical compensation.}
\label{fig:lstmstab}
\end{figure}

As shown in Fig.~\ref{fig:lstmstab}, the relative phase evolution over a 10~s measurement interval is divided into ten consecutive 1~s segments. Within each segment, the measured relative phase over the first 500~ms (solid black curve) is provided as input to the LSTM model, which subsequently predicts the relative phase evolution over the following 500~ms (green curve). Predictive phase compensation is numerically implemented by applying a phase correction equal in magnitude and opposite in sign to the predicted deviation from a reference phase. The resulting compensated relative phase is expressed as
\begin{equation}
\phi_{\mathrm{comp}}(t)=\phi_{\mathrm{gt}}(t)-\phi_{\mathrm{pred}}(t)+\phi_{\mathrm{ref}},
\end{equation}
where $\phi_{\mathrm{gt}}(t)$ and $\phi_{\mathrm{pred}}(t)$ denote the experimentally measured (ground truth) and LSTM-predicted relative phases, respectively, and $\phi_{\mathrm{ref}}$ is the target relative phase for stabilization. As evidenced by the compensated phase evolution (blue curves) in Fig.~\ref{fig:lstmstab}, the LSTM-based predictive compensation substantially suppresses the temporal fluctuations of the relative phase across all four fiber-optic channels during the prediction windows. The remaining deviations from the reference phase originate from the finite prediction accuracy of the LSTM model and represent the residual phase errors under ideal compensation conditions.

The MSEs associated with the ten prediction windows for each of the four fiber-optic channels are summarized in Tab.~\ref{tab:lstmmse}. The low prediction errors, together with the substantially reduced phase fluctuations observed in Fig.~\ref{fig:lstmstab}, demonstrate the potential of LSTM-based predictive compensation for mitigating channel-induced polarization errors. These results provide a basis for the subsequent experimental implementation of real-time quantum channel stabilization using an active polarization controller.

\begin{table}[ht]
\singlespacing
\centering
\caption{Mean squared errors (MSEs) of LSTM-based relative phase predictions over ten consecutive 500~ms prediction windows for each of the four fiber-optic channels. The last row reports the average prediction error for each channel.
\label{tab:lstmmse}}
\resizebox{0.6\textwidth}{!}{%
\begin{tabular}{ccccc}
\hline
Prediction & 5~km MSE & 10~km MSE & TQN MSE & BQN MSE\\
\hline
Prediction 1 & 0.2\% & 0.1\% & 0.3\% & 0.2\%\\
Prediction 2 & 0.1\% & 0.6\% & 0.3\% & 0.2\%\\
Prediction 3 & 0.04\% & 1.9\% & 0.1\% & 1.2\%\\
Prediction 4 & 0.07\% & 1.4\% & 0.03\% & 0.1\%\\
Prediction 5 & 0.02\% & 0.05\% & 0.1\% & 0.4\%\\
Prediction 6 & 0.04\% & 2.2\% & 0.09\% & 0.08\%\\
Prediction 7 & 0.1\% & 3.8\% & 0.1\% & 0.7\%\\
Prediction 8 & 0.2\% & 0.04\% & 0.2\% & 1.6\%\\
Prediction 9 & 0.2\% & 0.6\% & 0.04\% & 1.1\%\\
Prediction 10 & 0.2\% & 1.6\% & 0.01\% & 0.1\%\\
\hline
Average & \textbf{0.12\%} & \textbf{1.24\%} & \textbf{0.14\%} & \textbf{0.56\%}\\
\hline
\end{tabular}}
\end{table}
%


Table~\ref{tab:lstmmse} summarizes the MSEs of the LSTM-based relative phase predictions over ten consecutive 500~ms prediction windows for each of the four fiber-optic channels. The average prediction errors for the 5-km fiber spool, 10-km fiber spool, TQN, and BQN are 0.12\%, 1.24\%, 0.14\%, and 0.56\%, respectively. Despite variations in prediction accuracy across different channels and prediction windows, the relatively low prediction errors indicate the ability of the LSTM model to capture the temporal dynamics of channel-induced relative phase fluctuations under both laboratory and deployed network conditions. Since the residual phase error under ideal predictive compensation is directly determined by the discrepancy between the predicted and actual relative phases, these results further support the feasibility of LSTM-based predictive phase stabilization and motivate its subsequent experimental implementation for real-time quantum channel control.

\subsection{Experimental implementation of real-time quantum channel stabilization}



For the experimental implementation of real-time quantum channel stabilization, the LSTM-predicted polarization amplitude and relative phase variations are used to generate the corresponding compensation commands, which are transmitted to the polarization controller (PC) via a universal serial bus (USB) interface. The digital control commands are subsequently converted into analog electrical signals through a digital-to-analog converter (DAC). These signals are used to drive the PC, thereby dynamically adjusting the polarization transformation to compensate for the predicted channel-induced amplitude and relative phase fluctuations.

An important consideration in implementing LSTM-based predictive compensation is the finite latency associated with data acquisition, channel parameter estimation, data preprocessing, LSTM inference, and hardware execution. Since the LSTM predicts the temporal evolution of the channel parameters over a finite prediction horizon, the end-to-end system latency determines the fraction of the prediction window available for effective channel compensation. Table~\ref{tab:swhwlatency} summarizes the measured latencies associated with the individual software and hardware processes in the current experimental implementation. The total software processing latency ranges from 159 to 237~ms, while the hardware latency ranges from 117 to 188~ms, resulting in an overall system latency ranging from 276 to 425~ms. The effective control duration, defined as the remaining portion of the prediction window following the execution of the compensation commands, is given by
\begin{equation}
t_{\mathrm{control}}=\max\left(0,t_{\mathrm{pred}}-t_{\mathrm{latency}}\right),
\end{equation}
where \(t_{\mathrm{pred}}\) is the LSTM prediction horizon and \(t_{\mathrm{latency}}\) is the total end-to-end system latency. For the 500~ms prediction horizon employed in this work, the effective control duration ranges from 75 to 224~ms.

Within this temporal window, the predicted channel parameters remain available for proactive compensation of polarization fluctuations, without relying exclusively on previously measured channel conditions. The achievable stabilization performance within this window is governed by the prediction accuracy of the LSTM model, the temporal alignment between the predicted channel evolution and the applied compensation, and the response characteristics of the PC. These considerations highlight the importance of minimizing system latency to maximize the effective control duration and improve the performance of real-time quantum channel stabilization.

\begin{table}[ht]
\centering
\singlespacing
\caption{Measured software processing and hardware execution latencies associated with the experimental implementation of LSTM-based predictive quantum channel stabilization.
\label{tab:swhwlatency}}
\resizebox{0.4\linewidth}{!}{%
\begin{tabular}{ccccc}
\hline
Process & Latency\\
\hline
Time Tagger & ~25-31~ms\\
$\theta(t)$ estimation & ~60-97~ms\\
$\phi(t)$ estimation & ~60-90~ms\\
Lowpass Filter & ~1-2~ms\\
Normalization & ~1-2~ms\\
LSTM Loading & ~9-11~ms\\
Prediction & ~3-4~ms\\
\hline
Software Latency & ~159-237~ms\\
\hline
Hardware Latency & ~117-188~ms\\
\hline
Total SW and HW Latency & ~276-425~ms\\
\hline
\end{tabular}}
\end{table}

The quantum state fidelity between the target and measured states
provides a quantitative metric for evaluating the performance of the polarization compensation schemes. Among the various fidelity measures introduced in Refs.~\cite{Wang, Gu, Liang}, we adopt the Uhlmann--Jozsa
fidelity, defined as
\begin{equation}
    \label{eq:fid}
    F(\rho,\sigma)=
    \left(\operatorname{Tr}
    \sqrt{\sqrt{\rho}\sigma\sqrt{\rho}}\right)^2,
\end{equation}
where $\rho$ and $\sigma$ denote the density matrices of the target and measured quantum states, respectively, and $\operatorname{Tr}$ denotes the trace operation. Here, the quantum channels are assumed to be effectively
non-depolarizing, with polarization-dependent loss and phase
retardation remaining approximately constant over the relevant
1~ms acquisition timescale, and polarization decoherence arising from PMD being negligible across the photon spectral bandwidth. Under these conditions, each channel can be approximated by a frequency-independent Jones matrix within each
acquisition interval, thereby preserving the purity of an initially pure polarization state upon successful transmission. For a pure target state, the Uhlmann--Jozsa fidelity in
Eq.~\eqref{eq:fid} reduces to
\begin{equation}
F(\rho,\sigma)=\operatorname{Tr}(\rho\sigma).
\end{equation}
This expression enables the evaluation of the state fidelity
at a temporal resolution corresponding to the integration
time of 1~ms. Within the pure state approximation, the polarization density matrix can be expressed in the Bloch-sphere representation as
\begin{equation}
    \label{eq:rho}
    \rho = \frac{1}{2}
    \left[
    \mathrm{I}+\sin\theta\cos\phi\,\sigma_x
    +\sin\theta\sin\phi\,\sigma_y
    +\cos\theta\,\sigma_z
    \right],
\end{equation}
where $\theta$ and $\phi$ are the polar and azimuthal angles on
the Bloch sphere, respectively, $I$ is the $2\times2$ identity
matrix, and $\sigma_x$, $\sigma_y$, and $\sigma_z$ are the
Pauli matrices given by
\begin{equation}
    \label{eq:pauli}
    \sigma_x=\begin{pmatrix}
        0 & 1\\
        1 & 0
    \end{pmatrix}, \quad
    \sigma_y=\begin{pmatrix}
        0 & -i\\
        i & 0
    \end{pmatrix}, \quad
    \sigma_z=\begin{pmatrix}
        1 & 0\\
        0 & -1
    \end{pmatrix}.
\end{equation}
The target state density matrix $\rho$ is constructed using the
prescribed polarization parameters $(\theta_{\mathrm{tar}},
\phi_{\mathrm{tar}})$, while the measured state density matrix
$\sigma$ is reconstructed using the experimentally determined
parameters $(\theta_{\mathrm{meas}},\phi_{\mathrm{meas}})$
within each integration interval. The state fidelity is then subsequently calculated from the overlap between the target and reconstructed polarization density matrices.

To experimentally evaluate the effectiveness of our LSTM-enabled predictive polarization control, four representative target polarization states are considered: horizontal (\(|H\rangle\)), vertical (\(|V\rangle\)), diagonal (\(|D\rangle\)), and anti-diagonal (\(|A\rangle\)). The PC is employed to compensate for the channel-induced polarization distortions. Using the polarization state parameterization introduced previously, the four target states correspond to \((\theta,\phi)=(0,0)\), \((\pi,0)\), \((\pi/2,0)\), and \((\pi/2,\pi)\), respectively.

\begin{figure}[]
\centering\includegraphics[trim={0cm 0cm 0cm 0cm}, clip,width=1.0\textwidth]{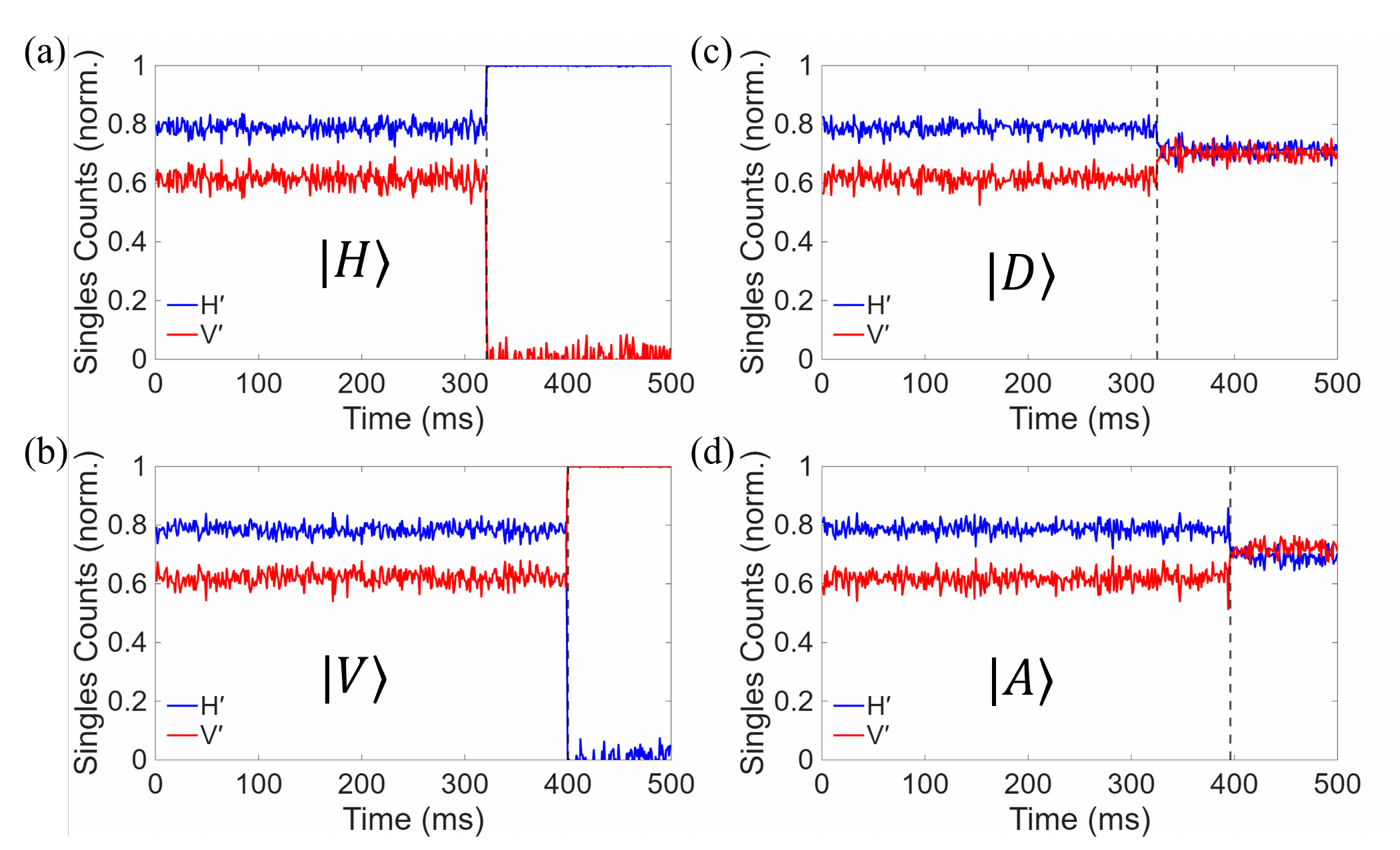}
\caption{Temporal evolution of the normalized photon counts measured in the horizontal ($H^{\prime}$) and vertical ($V^{\prime}$) polarization projections before and after the activation of LSTM-enabled predictive polarization control for four target polarization states: (a) $|H\rangle$, (b) $|V\rangle$, (c) $|D\rangle$, and (d) $|A\rangle$.}
\label{fig:hvdacounts}
\end{figure}

Figure~\ref{fig:hvdacounts} presents the temporal evolution of the normalized photon counts measured in the horizontal and vertical polarization projections before and after the activation of LSTM-enabled predictive control for arbitrary input polarization states. Upon activation of the PC, the photon counts redistribute according to the desired target polarization state. Specifically, the \(|H\rangle\) and \(|V\rangle\) target states exhibit nearly exclusive photon detection in their respective polarization projections, whereas the \(|D\rangle\) and \(|A\rangle\) target states exhibit approximately balanced photon counts between the two projections. These results provide direct experimental evidence of the ability of the predictive control system to manipulate the relative intensity of the two orthogonal polarization components.

\begin{figure}[]
\centering\includegraphics[trim={0cm 0cm 0cm 0cm}, clip,width=1.0\textwidth]{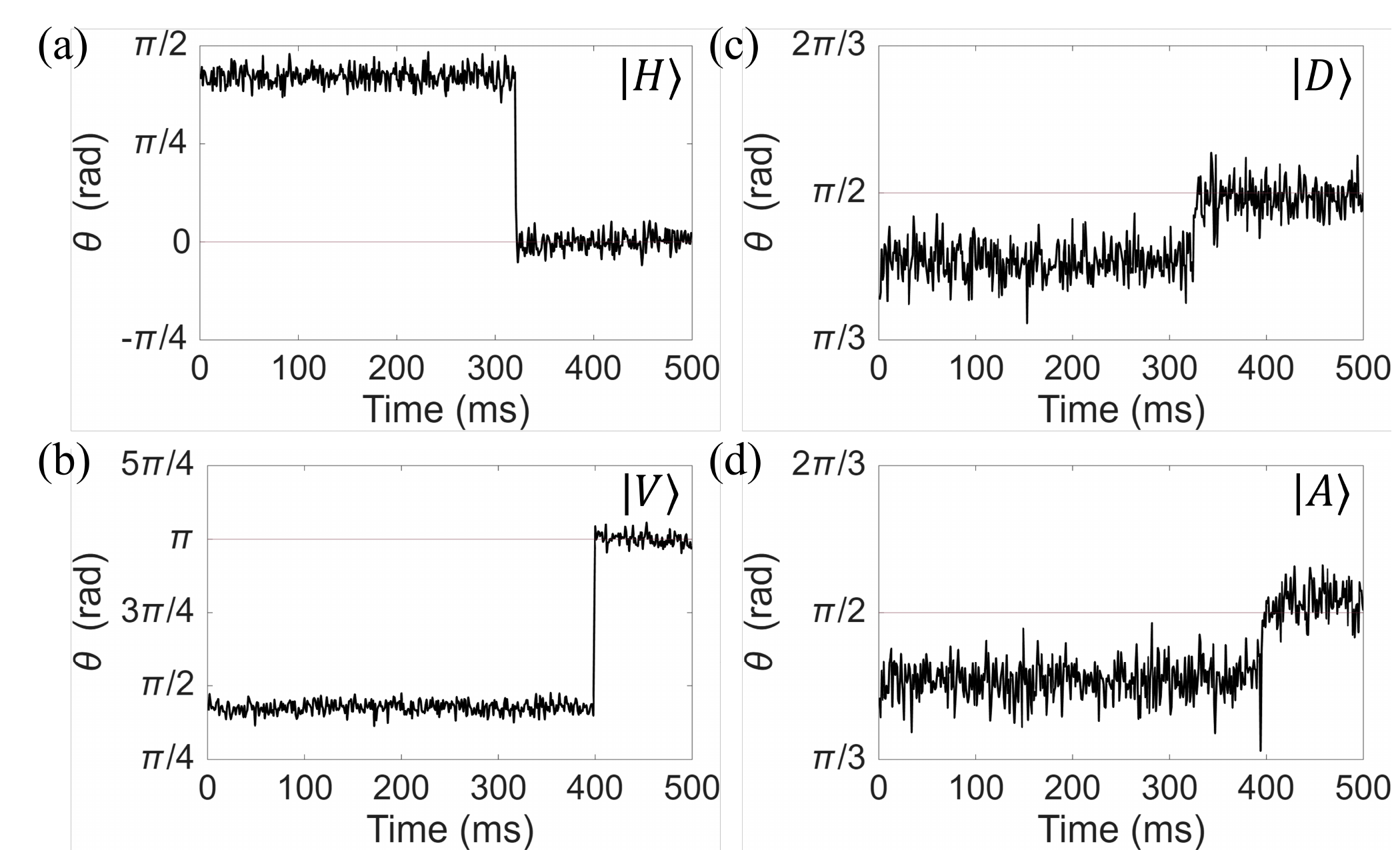}
\caption{Temporal evolution of the reconstructed polarization amplitude parameter ($\theta(t)$) before and after LSTM-enabled predictive polarization control for four target polarization states: (a) $|H\rangle$, (b) $|V\rangle$, (c) $|D\rangle$, and (d) $|A\rangle$. The horizontal garnet lines indicate the corresponding target values.}
\label{fig:hvdatheta}
\end{figure}

\begin{figure}[]
\centering\includegraphics[trim={0cm 0cm 0cm 0cm}, clip,width=1.0\textwidth]{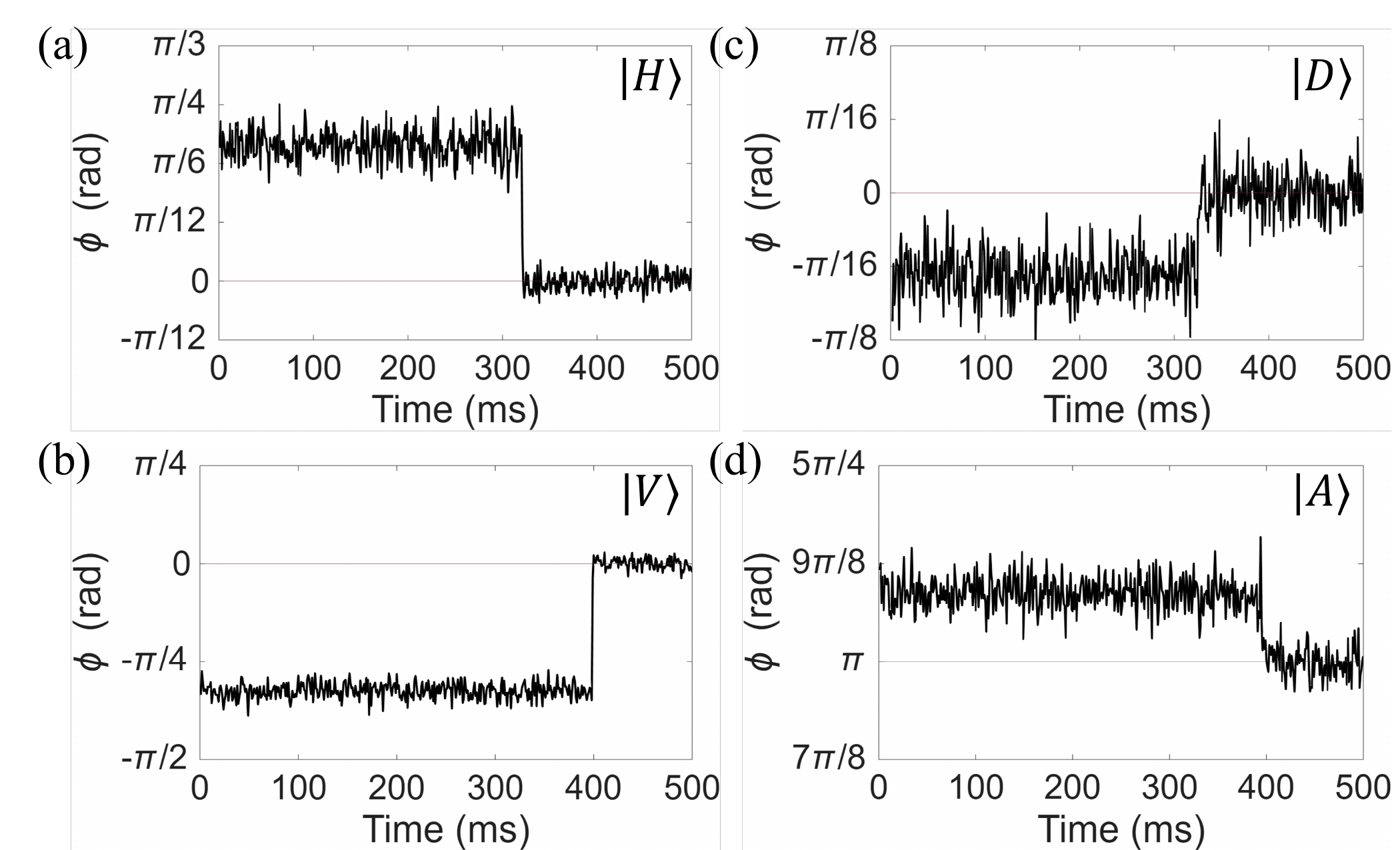}
\caption{Temporal evolution of the reconstructed relative polarization phase ($\phi(t)$) before and after LSTM-enabled predictive polarization control for four target polarization states: (a) ($|H\rangle$), (b) ($|V\rangle$), (c) ($|D\rangle$), and (d) ($|A\rangle$). The horizontal garnet lines indicate the corresponding reference phase values.}
\label{fig:hvdaphi}
\end{figure}

To further characterize the polarization transformations, the temporal evolution of the reconstructed polarization amplitude parameter \(\theta(t)\) and relative phase \(\phi(t)\) is presented in Fig.~\ref{fig:hvdatheta} and Fig.~\ref{fig:hvdaphi}, respectively. Before compensation, the reconstructed polarization parameters deviate from their respective target values. Following the activation of LSTM-enabled predictive control, both parameters approach their desired values, with the remaining deviations reflecting residual polarization errors. In particular, the simultaneous control of \(\theta(t)\) and \(\phi(t)\) enables the preparation and preservation of polarization superposition states, such as \(|D\rangle\) and \(|A\rangle\), which cannot be distinguished solely through intensity measurements in the H--V polarization basis.

\begin{figure}[]
\centering\includegraphics[trim={0cm 1cm 0cm 1cm}, clip,width=0.9\textwidth]{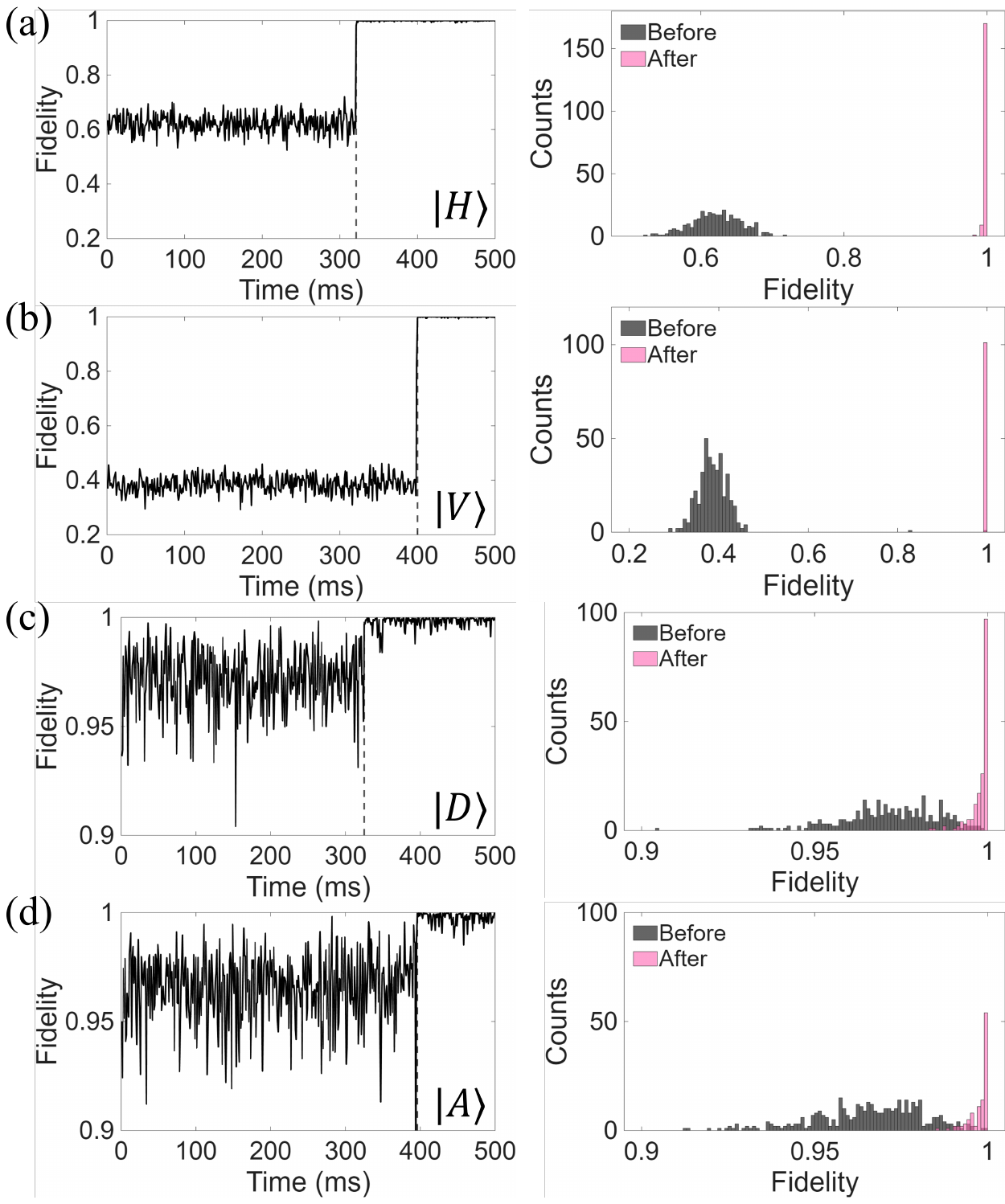}
\caption{ Temporal evolution of the polarization state fidelity (left column) and the corresponding fidelity distributions before and after LSTM-enabled predictive polarization control (right column) for four target polarization states: (a) ($|H\rangle$), (b) ($|V\rangle$), (c) ($|D\rangle$), and (d) ($|A\rangle$). The vertical dashed lines in the left column indicate the onset of predictive compensation.}
\label{fig:hvdafidelity}
\end{figure}

To quantitatively evaluate the performance of the predictive control system, Fig.~\ref{fig:hvdafidelity} presents the temporal evolution of the polarization state fidelity and the corresponding fidelity distributions before and after compensation for arbitrary input polarization states. A pronounced improvement in state fidelity is observed for the \(|H\rangle\) and \(|V\rangle\) target states following the activation of predictive control. Predictive compensation also improves the fidelities of the \(|D\rangle\) and \(|A\rangle\) states, concentrating their corresponding fidelity distributions near unity. For all four target polarization states, high state fidelities are consistently maintained throughout the experimentally observed control windows.

Taken together, the experimental results presented here demonstrate the feasibility of LSTM-enabled predictive polarization control for compensating channel-induced polarization distortions and implementing prescribed polarization transformations. In contrast to purely reactive compensation based on previously measured channel conditions, the proposed approach exploits the predicted temporal evolution of the channel parameters to enable proactive polarization control within the latency-constrained prediction window. This capability represents an important step toward preserving polarization-encoded quantum information in dynamically fluctuating fiber-optic quantum networks.



\section{Conclusion}

In conclusion, we have developed and experimentally demonstrated a machine learning-driven approach to predictive quantum channel stabilization, establishing an alternative paradigm to conventional reactive polarization compensation. By characterizing the temporal evolution of the polarization amplitude and relative phase of photonic qubits at a sampling rate of 1~kHz, we demonstrate that channel-induced polarization fluctuations exhibit learnable temporal correlations that can be exploited to anticipate their future evolution. A two-layer LSTM network trained on a combined dataset acquired from four distinct fiber-optic quantum channels, including both laboratory-based fiber spools and deployed metropolitan-scale fiber links, exhibits substantially improved predictive performance compared with models trained on individual channels. These results highlight the importance of incorporating diverse channel dynamics into the training process and the potential of developing robust predictive models applicable to heterogeneous quantum network environments.

Through numerical simulations based on experimentally measured polarization dynamics, we demonstrate the effectiveness of LSTM-based predictive compensation in suppressing channel-induced polarization fluctuations. More importantly, we translate this computational capability into an experimental demonstration of real-time quantum channel stabilization by integrating the LSTM predictions with an electronically driven PC. With a prediction horizon of 500~ms and an experimentally characterized end-to-end system latency ranging from 276 to 425~ms, the implemented system provides an effective stabilization window of 75 to 224~ms per prediction cycle, during which an average quantum state fidelity of approximately 0.99 is achieved across the four representative polarization states employed in the BB84 protocol. Further optimization of the computational pipeline, hardware response, and prediction architecture is expected to substantially extend the effective stabilization window and facilitate continuous predictive quantum channel control.

Beyond the immediate improvement in polarization stability, the broader significance of this work lies in introducing a software-driven approach to quantum channel control in which compensation is informed by the anticipated evolution of the channel rather than exclusively by its previously measured conditions. By shifting part of the stabilization burden from dedicated optical hardware to computational intelligence, the reported approach offers a promising pathway toward reducing hardware overhead, minimizing reliance on auxiliary classical reference signals, and improving the operational efficiency of polarization-encoded quantum communication systems. Furthermore, the underlying predictive control framework is not inherently restricted to polarization-encoded QKD but may be extended to other quantum networking applications requiring precise control of time-varying photonic degrees of freedom, including entanglement distribution, distributed quantum sensing, and interconnected quantum computing. Ultimately, this work establishes machine learning-driven predictive control as a promising enabling technology for the development of intelligent, adaptive, and readily scalable quantum networks, in which dynamically fluctuating quantum channels are not merely monitored and corrected, but actively anticipated and controlled.

\begin{backmatter}

\bmsection{Funding}
J.E.H., P.D., and T.L. acknowledge support from the U.S. National Science Foundation (NSF) through the ExpandQISE program under Award No. 2426699; E.W.S., I.D., D.R.R., and T.L. acknowledge support from the NSF CCSS program under Award No. 2503630; M.J.U.H., D.R.R., and T.L. also acknowledge support from the U.S. National Institute of Standards and Technology (NIST) through the CIPP program under Award No. 60NANB24D218.

\bmsection{Acknowledgments}
Author Contributions: T.L. conceived, designed, and supervised the overall project. E.W.S. and D.R.R. developed the LSTM architecture. E.W.S., J.E.H., P.D., M.J.U.H., and I.D. performed the experiments. All authors contributed to data analysis, manuscript preparation, and revision.

\bmsection{Disclosures}
The authors declare no conflicts of interest.

\bmsection{Data Availability}
Data underlying the results presented in this paper are not publicly available at this time but may be obtained from the authors upon reasonable request..

\end{backmatter}

\bibliography{references_02}

\end{document}